# AI Judges in Courts of the Future and the Right to a Fair Trial in the ECHR

*Vytautas Mizaras, Paulius Jurcys, Mark Fenwick, Brian D. Earp, Souichirou Kozuka, Sebastian Porsdam Mann, & Yogesh K. Dwivedi*[1]

## Abstract

This chapter examines concerns that AI might replace human judges, potentially compromising the right to a fair trial and other fundamental rule of law values. Rather than dismissing these concerns, we present a balanced analysis of the opportunities and challenges posed by AI-enhanced judicial decision-making. We explore this issue through the lens of Article 6 ECHR, examining potential applications including case management, evidence collection, and legal interpretation. We emphasise the critical need for transparency and robust safeguards to protect due process rights. Equally significant are questions surrounding perceptions of justice and the maintenance of public trust and legitimacy in judicial proceedings. Even sophisticated AI systems require continuous oversight and human interpretive expertise to ensure that litigants and the broader public perceive the technology and judicial role as efficient, fair, and reliable. The chapter concludes by developing a typology of AI in judiciary—from judicial clerks to bureaucratic judges to R. Dworkin’s idealised “Judge Hercules”—examining how AI can enhance traditional judicial capabilities and improve overall judicial performance.

[1] Prof. S. Kozuka’s work was supported by JST Moonshot R&D Grant Number JPMJMS2215. Sebastian Porsdam Mann’s work was supported by a Novo Nordisk Foundation Grant for a scientifically independent International Collaborative Bioscience Innovation & Law Programme (Inter-CeBIL programme - Grant Number NNF23SA0087056).

# Outline

# 1. Introduction

As early as 1963, Reed C. Lawlor, an American attorney, anticipated the transformative potential of new technologies in the legal field. “The computer,” he observed, “is not a substitute for lawyers and judges. It is a tool that will lighten their burdens and aid them in achieving clear thinking more readily and with less fatigue.”[2] Lawlor’s perspective captures a timeless question: the capacity of technological progress to augment and enhance human capabilities while preserving the uniquely human qualities deemed central to the administration of justice and the rule of law.

Modern developments have dramatically exceeded these early expectations. Today’s large language models (LLMs), representing our primary focus in this chapter, have demonstrated previously unseen generative and reasoning capabilities. Unlike earlier judicial AI systems that performed narrow tasks, such as the COMPAS risk assessment tool,[3] LLMs can engage in complex legal analysis,[4] follow extended chains of logic, and generate detailed justifications for their conclusions. This is particularly significant given that reasonable argumentation lies at the core of judicial decision-making. Where earlier systems offered only opaque outputs, LLMs now provide explicit, contestable reasoning chains that human judges can scrutinise, debate, and accept/ reject.[5]

Even before these advancements, the rapid pace of the technology had led some to foresee their imminent impact on the judiciary. In 2016, Dutch computer scientist J. van den Herik offered a provocative prediction. By 2030 or 2040, AI systems could deliver most judicial decisions autonomously.[6] His vision suggested a profound transformation of legal systems, one in which humans could relinquish control and accept judgments rendered by machines.

---

[2] Reed C Lawlor, R C Lawlor, ‘What Computers Can Do: Analysis and Prediction of Judicial Decisions’ (1963) 49(4) *ABA J* 337.

[3] Anthony Potts, ‘Implementation of Risk Assessment Tools in the Criminal Justice System: What Is a Fair Approach?’ (Roosevelt Institute, 30 October 2020) <https://rooseveltinstitute.org/wp-content/uploads/2020/10/RN_EmergingFellows_AnthonyPotts_IssueBrief_202010.pdf> accessed 7 May 2025.

[4] Daniel M Katz, Michael J Bommarito, Shang Gao and Pablo Arredondo, ‘GPT-4 Passes the Bar Exam’ (2024) 382(2270) *Philos. Trans. R. Soc. A* 20230254.

[5] Sebastian Porsdam Mann, Brian D Earp, Peng Liu, and Julian Savulescu, ‘Reasons in the Loop: The Role of Large Language Models in Medical Co-Reasoning’ (2024) 24(9) *Am J Bioeth* 105-107.

[6] Jaap van den Herik, ‘In 2030 zullen computers rechtspreken’ (*Mr Online*, 31 October 2016) <https://www.mr-online.nl/in-2030-zullen-computers-rechtspreken/> accessed 7 May 2025.

This vision of post-human machinic justice raises questions about legitimacy, accountability, and the role of human discretion in the administration of justice. What happens to the essential values of fairness and understanding when the gavel is in the hands of a software-powered algorithm?

AI systems can assume various roles within the judiciary, each of which would require its own norms and rules.[7] On the one hand, they might serve as AI assistants, supporting judges by conducting research tasks, predicting outcomes, drafting decisions, and streamlining the decision-making process. In this capacity, AI enhances human judgment without supplanting it, acting as a tool for efficiency and precision. On the other hand, AI systems might take on a more transformative role as “e-judges” or “robot judges,” replacing human judges entirely and deciding cases autonomously in fully automated judicial proceedings.[8] These extremes represent distinct paths forward, each raising ethical, legal, and institutional questions about justice’s future and human agency’s place within it.

In this context, ensuring compliance with fundamental rights and principles enshrined in human rights instruments is a critical prerequisite for using AI in the judiciary and one of its most formidable challenges. From a European perspective, the potential for AI to shift from assistant to decision-maker, potentially replacing human judges, raises significant concerns reflected in recent legal and ethical frameworks. As the European Commission for the Efficiency of Justice (CEPEJ) observes, when AI tools are employed to resolve disputes or assist judicial decision-making, they must not compromise the essential guarantees of access to a—presumably human—judge.[9]

Most significantly, aligning AI in the judiciary requires meeting the standards with the individual rights codified in the European Convention on Human Rights (ECHR). This includes upholding the guarantees of a fair trial—particularly the right to a legally established judge, the right to an independent and impartial tribunal, and the principle of equality of arms in judicial proceedings.[10] These requirements demand a high degree of technical sophistication and a deep commitment to preserving the core values that define justice itself.

---

[7] Brian D Earp and others, ‘Relational Norms for Human-AI Cooperation’ (arXiv, 17 February 2025) <https://arxiv.org/abs/2502.12102 accessed 7 May 2025.

[8] For clarity: robots are not the same as AI—they are physically embodied. An AI system could act as an e-judge without being a robot judge, whereas a robot judge would necessarily be an AI judge.

[9] CEPEJ, European Ethical Charter on the Use of Artificial Intelligence in Judicial Systems and Their Environment (Adopted at the 31st plenary meeting of the CEPEJ, Strasbourg, 3-4 December 2018), 8.

[10] *Ibid* 15.

Given the European legal landscape, which emphasises human rights and oversight, we explore the implications of AI judges from the perspective of Article 6 of the ECHR. The chapter proceeds as follows. Section 2 critically assesses the compatibility of AI systems with the procedural and substantive guarantees of Article 6 of the ECHR, identifying areas of tension, such as adversarial principles, judicial reasoning, and public hearings, alongside domains where AI may enhance justice, including legal certainty, independence, and efficiency. Section 3 introduces a typology of use cases based on distinct judicial roles—from clerks and bureaucratic adjudicators to the quasi-mythical “Judge Hercules.” The goal of the typology is to emphasise the plurality of functions that AI might perform in a judicial context, and the need to reconcile each of these functions with Article 6, and other, human rights guarantees.

# 2. Article 6 of the ECHR and the Risks of AI “Replacing” Human Judges

## *2.1. The Right to a Fair Trial*

### *Background & Core Principles*

The fundamental task of a court is to uphold and serve the rule of law, a cornerstone of every democratic society.[11] A key aspect of the rule of law is ensuring both procedural and substantive legal protection of individuals.[12] While people expect speed and efficiency for routine matters, they seek processes that make them feel seen and heard when decisions involve complex fact assessments and conflict resolution. Yet, not all judicial tasks are complex; routine matters like default judgments are well-suited for automation. AI might help distinguish these from cases needing deeper analysis, enhancing efficiency and allowing judges to focus on more complex matters. This division of labour streamlines processes, and facilitates focusing on more challenging cases.

If we were to design a system where an AI-powered judge replaces human judges, the AI judge would need to fully assume all the tasks of a human judge during legal proceedings, including those requiring the elusive “human touch.” While judges act as information processors and problem solvers—roles AI could replicate—judging also requires empathy, moral reasoning, and navigating human complexities, which AI struggles to match.[13] A judge’s role goes beyond information processing, involving fact analysis, legal interpretation, and applying discretion to resolve ambiguities, develop principles, and manage cases.

[11] Tom Bingham, *The Rule of Law* (Allen Lane 2010).
[12] *Ibid.*

In criminal cases, AI can propose sentences, but human judges weigh evidence, sometimes opting for community service, therapy, or restorative measures. Judges recognise each defendant’s uniqueness, may extend mercy, and offer second chances—discretion grounded in an empathy that algorithms entirely lack.[14] Moreover, judicial decisions never occur in isolation. Broader societal impacts, community values, and parties’ circumstances shape outcomes. Finally, judicial reasoning intertwines rational analysis with intuition and moral judgment. During periods of social transition or crises of various kinds, this heightened human role becomes even more critical.

The right to a fair trial is at the core of human rights protection. Ensuring a fair trial is one of the most fundamental principles of any democratic society under the rule of law.[15] Since its establishment in 1959, the European Court of Human Rights (ECtHR) has interpreted Article 6 of the ECHR in its case law for more than sixty years. As a result, its jurisprudence has made the ECHR amongst the most significant documents for developing the right to a fair trial.

Judges have a duty to uphold fairness throughout all stages of legal proceedings, as any breach may violate the right to a fair trial. Article 6 of the ECHR applies to AI use in the justice system, dividing its guarantees into those that can be maintained and those at risk. Guarantees like independence, impartiality, timely proceedings, and legal certainty, in our opinion, may be advanced via AI support. However, principles such as adversarial proceedings, equality of arms, reasoned decisions, and public hearings may be compromised by AI use. As such, the starting point of any discussion needs to be a recognition of the contingency of the effects of AI upon the operation of this right.

---

[13] Psychology research contests the idea that empathy is essential for justice, as we tend to empathise more with those who resemble us or seem attractive, making rational compassion a more appropriate guide. See Paul Bloom, ‘Empathy and Its Discontents’ (2017) 21(1) *TiCS* 24–31.

[14] This does not eliminate the risk of human bias, as studies show less attractive defendants often face harsher judgments. We must ask: is the judge’s ‘unique character’ a meaningful moral judgment beyond AI’s reach, or simply a gateway to human prejudice? Richard A Kulka and Joan B Kessler, ‘Is Justice Really Blind? The Influence of Litigant Physical Attractiveness on Juridical Judgment’ (1978) 8(4) *J Appl Soc Psychol* 366–81; Dennis J Devine and David E Caughlin, ‘Do They Matter? A Meta-Analytic Investigation of Individual Characteristics and Guilt Judgments’ (2014) 20(2) *Psychol Pub Pol’y & L* 109.

[15] *Pretto and Others v. Italy* (1983), para 21.

The ECtHR has consistently held that the right to adversarial proceedings and the principle of equality of arms are fundamental components of a fair trial. These rights ensure that all parties have the opportunity to know and respond to the evidence or observations presented, influencing the court’s decision. These principles take on renewed significance when integrating AI-based tools into the decision-making process. For the right to adversarial proceedings to be preserved, it is crucial to make both quantitative and qualitative information about the AI system publicly accessible—especially to the parties involved in the trial.

Such transparency allows parties to understand the construction of the system’s scales, assess their limitations, and challenge them effectively before a judge.[16] Transparency must extend to the workings of the AI algorithm itself, which must be communicated in clear, understandable human language. While earlier AI systems were “black boxes,” modern open-source LLMs enable detailed examination of their reasoning processes. However, if these systems remain closed and proprietary, parties are deprived of the opportunity to scrutinise and challenge their reasoning correctly. This is particularly crucial as these systems can generate sophisticated arguments requiring proper adversarial examination.

In addition, the principle of equality of arms demands a “fair balance” between the parties in judicial proceedings. Fairness in this context is not merely procedural; it is substantive, ensuring that neither side is placed at a significant disadvantage. However, the increasing use of AI in courtrooms poses a potential challenge to this equilibrium.

AI-based tools may enhance efficiency and accessibility for certain parties—such as the state, well-resourced companies, or individuals with high levels of technological literacy. Yet, they can simultaneously create barriers for others, particularly those less familiar with technology or without access to adequate resources.[17] As AI systems become more complex, courts may rely on computer experts, creating a risk that wealthier parties could gain an advantage through better access to such expertise. This could undermine the fairness ensured by the principle of equality of arms. To safeguard fairness and public trust, courts must ensure equal access to necessary tools and expertise for all parties, regardless of resources.

[16] CEPEJ (n 9), 47.

[17] CEPEJ (n 9), 47–48.

To uphold the principle of equality of arms, it is therefore essential that when a judge intends to rely on AI-based technology in decision-making, the affected party is granted open access to the AI algorithm, which forms the basis of that decision, whatever form such reliance takes. This access should enable the party to challenge the algorithm’s scientific validity, scrutinise the weight assigned to various elements, and identify any potential errors in its conclusions.[18]

However, the opacity of many AI systems makes it extremely difficult for litigants to challenge their use, as they cannot know if suspect factors influenced those decisions.[19] Such opacity clearly undermines fairness and accountability in judicial proceedings.

### *The Reasons for Judicial Decisions*

As a fundamental assurance to the parties that their case has truly been heard, courts are obligated to provide sufficient reasons for their decisions.[20] This requirement is not merely procedural—it is essential to fostering respect for judicial decisions among both the parties and society at large. A human judge reaches a reasoned decision by analysing the facts, applying the relevant law, and constructing coherent legal argumentation.

A proper “justification” is more than a statement of the outcome. It is a transparent and articulated explanation of the reasoning behind the judgment, demonstrating why the decision is valid, reliable, just, and reasonable. Equally important, the reasons provided must enable the parties to make effective use of any available right of appeal.[21] Without clear and comprehensive reasoning, the ability to challenge a decision meaningfully is compromised, eroding trust in the judicial process and the rule of law itself.

Earlier machine-learning and first-generation generative AI systems suffered from the “black-box” problem: they could not explain how they reached their conclusions.[22] A new wave of “reasoning models”—OpenAI’s o-series (GPT-o1, o3, o4-mini), Google’s Gemini 2.5 Pro, DeepSeek-R1 and extended-thinking modes like Claude—has begun to overcome that limitation.[23] Through chain-of-thought prompting,[24] retrieval-augmented generation[25] and tool integration, these models produce step-by-step textual explanations that emulate human reasoning, construct arguments, identify inferences and, where configured, cite supporting sources. This marks a shift from earlier AI that relied mainly on statistical correlations and offered little or no narrative justification for their outputs to users and researchers.

---

[18] CEPEJ (n 9), 55.

[19] See eg, Brian Christian, *The Alignment Problem: Machine Learning and Human Values* (W W Norton & Company 2020).

[20] *H v Belgium* App no 8950/80 (1987) para 53.

[21] *Hirvisaari v Finland* App no 49684/99 (2001) para 30.

[22] Cynthia Rudin, ‘Stop Explaining Black Box Machine Learning Models for High-Stakes Decisions and Use Interpretable Models Instead’ (2019) 1 *Nat Mach Intell* 206–15.

However, the critical question for the judiciary is not merely whether AI *can* generate text that *appears* reasoned, but whether this AI-generated reasoning meets the rigorous standards required for judicial decisions under Article 6. Significant challenges remain regarding AI-generated reasoning, particularly the uncertainty over whether the provided “chain-of-thought” truly reflects the algorithm’s decision-making process or is merely a plausible post-hoc explanation.[26] If the reasoning is opaque or disconnected from the actual process, it undermines the principle of reasoned decisions central to ECHR Article 6. Even with more interpretable models, understanding specific outputs often remains elusive, especially with proprietary systems. This echoes longstanding “black box” concerns and raises transparency issues that could impact public trust and the perceived legitimacy of AI-assisted judicial decisions.

Post-hoc rationalisation is not unique to AI; legal realism and cognitive science[27] show human judges likewise construct after-the-fact justifications.[28] While this bias is checked

---

[23] OpenAI, ‘Learning to Reason with LLMs’ (*OpenAI*, 12 September 2024) <https://openai.com/index/learning-to-reason-with-llms/> accessed 7 May 2025; Daya Guo and others, ‘Deepseek-R1: Incentivizing Reasoning Capability in LLMs via Reinforcement Learning’ (arXiv, 29 January 2025) <https://arxiv.org/abs/2501.12948> accessed 7 May 2025.

[24] Jason Wei and others, ‘Chain-of-Thought Prompting Elicits Reasoning in Large Language Models’ (2022) 35 *Adv Neural Inf Process Syst* 24824–37.

[25] Patrick Lewis and others, ‘Retrieval-Augmented Generation for Knowledge-Intensive NLP Tasks’ (2020) 33 *Adv Neural Inf Process Syst* 9459–74.

[26] Tamera Lanham and others, ‘Measuring Faithfulness in Chain-of-Thought Reasoning’ (arXiv, 17 July 2023) <https://arxiv.org/abs/2307.13702> accessed 7 May 2025; Miles Turpin, Julian Michael, Ethan Perez & Samuel Bowman, ‘Language Models Don’t Always Say What They Think: Unfaithful Explanations in Chain-of-Thought Prompting’ (2023) 36 *Adv Neural Inf Process Syst* 74952–65.

[27] Richard E Nisbett & Timothy D Wilson, ‘Telling More Than We Can Know: Verbal Reports on Mental Processes’ (1977) 84(3) *Psychol Rev* 231; Chris Fields, James F Glazebrook & Michael Levin, ‘Principled Limitations on Self-Representation for Generic Physical Systems’ (2024) 26 *Entropy* 194.

[28] Oliver W Holmes, ‘Codes, and the Arrangement of the Law’ (1870) 5 *Am L Rev* (stating that “[i]t is the merit of the common law that it decides the case first and determines the principle afterwards”); Dan Simon, ‘A Third View of the Black Box: Cognitive Coherence in Legal Decision Making’ (2004) 71 *U Chi L Rev* 511; Wei Lu

through imperfect review and ethical rules, AI’s code could in theory permit verification of its reasoning at depths impossible or intrusive for human minds. Nevertheless, despite any future gains in transparency, the decisive difference today remains legal accountability, which rests squarely on human judges and courts.

AI systems cannot bear legal responsibility for their outputs; this remains with the human judge who adopts and endorses the reasoning. The complexity of AI systems, particularly proprietary systems, challenges the adversarial process and equality of arms, limiting parties’ ability to scrutinise AI-influenced reasoning and undermining fair trial guarantees. While AI can *assist* in drafting and exploring reasoning, judges must critically evaluate, amend if necessary, and *assume full authorship* of decisions. Human judicial reasoning is essential, serving as a substantive guarantee of fairness, accountability, and legitimacy—not merely a procedural step.

Legitimacy is central to the judiciary, and public trust depends on judgments being delivered—and owned—by human judges. Although LLMs can draft persuasive legal text, people may not accept rulings resting solely on algorithms. Thus, any AI-assisted decision must include a transparent, reasoned justification authored and endorsed by the judge personally.

### *A Public Hearing*

As a cornerstone requirement of a fair trial, the public hearing requirement mandates transparency and accountability by preventing justice from being administered in secrecy. By ensuring proceedings and decisions remain open to scrutiny, it protects litigants, strengthens confidence in courts, and reinforces trust in the judiciary and the wider legal system.

The right to a public hearing, in principle, also encompasses the right to an oral hearing in proceedings before a court of first and only instance. This right is fundamental to ensuring that parties have the opportunity to present their case fully and be heard directly by the court. Exceptions to this requirement are permissible only in exceptional circumstances, where

---

and Daniel L Chen, ‘Motivated Reasoning in the Field: Polarization of Prose, Precedent, and Policy in U.S. Circuit Courts, 1891–2013’ (2025) 20(3) *PLoS ONE* e0318790.

dispensing with an oral hearing is justified and does not undermine the fairness of the proceedings.[29]

ECHR Article 6(1) also stipulates that judgments must be pronounced publicly. At first glance, this wording might suggest that reading the judgment aloud in open court is mandatory. However, the ECtHR has interpreted this requirement with some flexibility. The Court has held that “other means of rendering a judgment public” may also satisfy the provision if the principle of sufficient publicity is maintained. What matters most is that the judgment is accessible, and its public nature serves to uphold transparency and accountability in the administration of justice.

The requirement of a public hearing poses significant challenges to the concept of an AI-equipped judge. As discussed previously, while AI systems have historically been described as opaque “black boxes,” modern open-source LLMs and other AI tools can provide transparent reasoning processes. The challenge is not technical opacity but ensuring proper public access to and scrutiny of these reasoning processes, particularly when they influence judicial decisions.

Entrusting adjudication to an AI judge risks justice being delivered in secrecy, especially when proprietary algorithms kept as trade secrets block oversight and accountability. The danger increases if the system has no obligation to disclose its reasoning. Supposedly “simple” cases assigned to AI are often heard by courts of first and only instance, where parties are entitled to an oral hearing. An AI, lacking human presence, cannot meet that requirement, illustrating the conflict between technological efficiency and the transparency, accountability, and legitimacy essential to a fair trial.

An entirely autonomous AI judge would violate core safeguards of Article 6(1) of the ECHR. Lacking a public courtroom and a human authority to pronounce rulings, it cannot deliver the public and oral hearing or the public pronouncement of judgments that underpin transparency and accountability.[30] Justice would risk becoming invisible, eroding legitimacy. By contrast, deploying AI merely as an assistive tool while a human judge remains visibly in charge preserves these guarantees. Human oversight keeps proceedings open, decisions explainable, and the administration of justice accessible to litigants and society at large.

[29] See, eg, *Allan Jacobsson v Sweden* (No 2) App no 16970/90 (1998) para 46; *Fredin v. Sweden* (No 2) App no 18928/91 paras 21–22; *Mirovni Inštitut v. Slovenia* App no 32303/13 (2018) paras 36–37; *Göç v Turkey* App no 36590/97 (2002) para 47, with further references.

[30] An AI judge could accept spoken arguments and respond via text-to-speech, expanding access for litigants uncomfortable with written filings. Live-streamed hearings would boost transparency, engagement, expedite justice, and reinforce legitimacy.

## *2.2. The Uses of AI that Are Likely to be Compatible with Article 6 Guarantees*

The independence and impartiality of courts and judges are paramount to safeguarding the rule of law and ensuring the effective functioning of the judicial system as a whole. When determining whether a tribunal can be considered independent, the ECtHR evaluates statutory criteria such as the manner in which tribunal members are appointed, the duration of their terms of office, and the existence of adequate safeguards against external pressures.[31]

In this context, the perception of independence is also significant. Public confidence in the judiciary depends not only on actual independence but also on its appearance.[32] Judicial independence requires that judges be free from undue influence, whether from external sources or within the judiciary itself. Internal judicial independence is particularly vital, ensuring that individual judges are not subject to directives or pressures from colleagues or court officials, including those in administrative roles such as the court president. These safeguards are essential to maintaining the integrity and impartiality of judicial decision-making.

While AI systems are, in theory, insulated from external influence, human judges may be vulnerable to such pressures, including public opinion and media scrutiny. However, a different risk arises with the integration of AI in the judiciary: judges could face indirect pressure to rely on AI systems in the courtroom, even when they might have reservations about their appropriateness or accuracy.[33]

The risk of judges being pressured to rely on AI-based technologies is evident in the United States, particularly with the use of the COMPAS risk assessment software during sentencing. Advocates in academia and the judiciary have promoted the adoption of these tools, and some states now mandate their use in sentencing proceedings. This creates real pressure for judges to incorporate COMPAS assessments into their decisions. Another complication arises from cognitive biases, such as anchoring. When COMPAS indicates a high risk of recidivism, judges may be inclined to rely heavily on this assessment, potentially leading to harsher sentences.[34] This reliance reflects the broader phenomenon in which individuals place significant trust in computer-generated outcomes, often elevating a machine’s suggestion to the level of a final decision.

---

[31] *Ramos Nunes de Carvolho e Sá v Portugal*, App nos 55391/13, 57728/13, 74041/13 (2018), paras 153–156.

[32] *Sramek v Austria*, App no 8790/79 (1984), para 42.

[33] CEPEJ (n 9), 48.

However, judges must remain vigilant and critically assess AI-generated recommendations, ensuring they do not abdicate their independent judgment. Judicial independence demands that judges prioritise values beyond what algorithms can capture and resist blindly deferring to AI outputs. AI use in decision-making must align with the rule of law and uphold judicial independence.[35] The key challenge is whether judges can confidently challenge AI results when justice requires it, as overreliance on AI risks undermining their discretion and reasoning.

Impartiality, at its core, demands the absence of prejudice or bias.[36] Under the subjective test, a judge is presumed to be personally impartial unless evidence proves otherwise. Yet, numerous studies reveal that judicial decisions can be influenced by extraneous factors of which human judges may be unaware. For example, research has shown that parole decisions were significantly less favourable when judges were hungry, with the likelihood of granting parole increasing after a lunch break.[37] AI systems offer a unique opportunity to address such biases. By detecting in real-time when extraneous factors may be influencing decision-making, AI tools can assist judges in recognising their own unintentional biases. Behavioural nudges and judicial education could help mitigate biases that could be pre-programmed in AI tools, ensuring more consistent and equitable treatment for all parties. Ultimately, AI literacy programmes and intelligent integration of AI tools in this way have the potential to enhance the fairness of the legal system, not by replacing human judgment, but by supporting it in meeting the high standard of impartiality essential to justice.

---

[34] ‘State v Loomis: Wisconsin Supreme Court Requires Warning Before Use of Algorithmic Risk Assessment in Sentencing’ (2017) 130(5) *Harv L Rev* 1530–1537.

[35] CEPEJ (n 9), 8.

[36] Under ECtHR case law, impartiality is assessed via two tests: subjective—examining a judge’s personal bias—and objective—evaluating whether the tribunal’s composition offers guarantees eliminating legitimate doubts about neutrality and ensuring fairness. See *Micallef v Malta* App no 17056/06 (2009) para 93.

[37] But this has been subject to criticism, based on numerous empirical evidence challenging the ‘hungry judges’ allegation. *See* Andreas Glöckner, ‘The Irrational Hungry Judge Effect Revisited: Simulations Reveal That the Magnitude of the Effect Is Overestimated’ (2016) 11(6) *JDM* 601–610; Konstantin Chatziathanasiou, ‘Beware the Lure of Narratives: “Hungry Judges” Should Not Motivate the Use of “Artificial Intelligence” in Law’ (*SSRN*) <https://ssrn.com/abstract=4011603> accessed 8 May 2025; Daniel Lakens, ‘Impossibly hungry judges’ (The 20 % Statistician, 3 July 2017) <https://daniellakens.blogspot.com/2017/07/impossibly-hungry-judges.html> accessed 8 May 2025.

The principle of legal certainty, a foundational element of the rule of law, is implicit throughout the ECHR. The law demands predictability and consistency, but irrelevant factors can still cause divergent outcomes in similar cases. AI can help address this by analysing decisions to identify relevant similarities and differences between different cases and fact patterns. As a result, if used wisely, AI systems could have wide-ranging systemic effects of enhanced consistency in judicial reasoning. In the same vein, by reducing the influence of irrelevant factors, AI tools could help ensure that similar cases are treated alike and different cases appropriately. This supports legal certainty and strengthens public trust in the judiciary.

Legal uncertainty can also be reduced when AI algorithms quantify the likelihood of a legal claim being validated or rejected.[38] By offering greater predictability, AI tools potentially enable individuals to better assess their legal position and argumentation, leading to improved decision-making and greater legal certainty and legitimacy. As Reed C. Lawlor observed, “it is not certainty we seek in the law; it is “less uncertainty.” Scientific methods and computers can help us reduce uncertainty.”[39] In this sense, AI becomes a valuable tool for narrowing the margins of unpredictability in legal processes, strengthening public confidence in the rule of law while preserving the flexibility required for justice.

The reasonableness of the length of proceedings must be assessed in the light of the circumstances of the case and with reference to other criteria, in particular the complexity of the case, the conduct of the applicant and of the relevant authorities, and what is at stake for the applicant in the dispute. Pursuant to Article 6(1) ECHR, everyone is entitled to have their case heard within a reasonable time. The ECtHR has consistently emphasised “the importance of administering justice without delays that could undermine its effectiveness and credibility.”[40] The reasonableness of the length of proceedings is evaluated in light of the specific circumstances of each case, with reference to several key factors.[41] These include the complexity of the case, the conduct of both the applicant and the relevant authorities, and the stakes involved for the applicant in the dispute.

---

[38] CEPEJ (n 9), 41.

[39] Lawlor (n 1), 339.

[40] *Katte Klitsche de la Grange v Italy* App no 12539/86 (1994) para 61; *Bottazzi v Italy* App no 34884/97 (1999) para 22; *Scordino v It*aly (No 1) App no 36813/97 (2006) para 224.

[41] *Frydlender v France* App no 30979/96 (2000) para 43; *Comingersoll SA v Portugal* App no 35382/97 (2000) para 19.

Article 6(1) ECHR requires Contracting States of the Council of Europe to organise their legal systems in a manner that ensures courts can deliver final decisions within a reasonable time.[42] Despite this obligation, violations of the right to a fair trial remain the most frequently identified by the ECtHR, accounting for nearly 40% of its findings.[43] Alarmingly, more than half of these violations arise from the excessive length of proceedings.[44] This is one aspect of a persistent challenge for legal systems: balancing thorough adjudication with the need for timely justice to uphold public confidence and the rule of law.

Given that excessive delays in proceedings constitute the most frequently identified violation by the ECtHR, integrating AI systems into judicial processes could offer a promising solution. By enhancing efficiency and accelerating case management, AI systems could help states organise their legal systems to better comply with the requirement under Article to hear cases within a reasonable time. The potential to reduce procedural delays and streamline judicial workflows is one of the most significant benefits of incorporating AI tools into the administration of justice.

AI systems have the potential to provide judges with valuable insights into case management by revealing when, where, and why delays occur. This level of analysis could enable judges to address inefficiencies and ensure smoother case progress. Additionally, AI systems may be equipped with legal information retrieval capabilities and can significantly streamline the drafting process by presenting judges with the most relevant excerpts from previous and similar cases.[45]

---

[42] *Comingersoll SA v Portugal* App no 35382/97 (2000) para 24; *Lupeni Greek Catholic Parish and Others v Romania* App no 76943/11 (2016) para 142.

[43] Alice Donald, Jane Gordon and Philip Leach, ‘The UK and the European Court of Human Rights’ (Equality and Human Rights Commission Research Report 83) <https://www.equalityhumanrights.com/sites/default/files/83._european_court_of_human_rights.pdf> accessed 8 May 2025.

[44] *Ibid*.

[45] Nirmalie Wiratunga and others, ‘CBR-RAG: Case-Based Reasoning for Retrieval Augmented Generation in LLMs for Legal Question Answering’ in *ICCBR* (Springer Nature Switzerland, Cham, June 2024) 445–460.

### *2.4. Specific Guarantees in Criminal Matters*

Article 6(2) ECHR enshrines the principle of the presumption of innocence, a fundamental safeguard that must always be upheld by the judge. However, the use of risk assessment tools to determine a defendant’s risk score introduces a potential threat to this principle. These scores, by their nature, are likely to influence judicial decision-making, potentially undermining the presumption of innocence.

As noted, algorithms can perpetuate or even amplify existing biases and stereotypes, leading to outcomes that may be discriminatory. Moreover, judges, in an effort to mitigate personal and societal risks of recidivism, often impose harsher sentences on defendants with high-risk scores. This tendency reflects the significant weight such scores can carry in judicial reasoning, sometimes at the expense of individualised assessments. On the other hand, once guilt is established, AI-based tools could offer certain advantages in helping to determine prison sentences. Their use may promote greater consistency across comparable cases, helping to address disparities in sentencing.[46] The challenge lies in ensuring that these tools support fairness and justice, rather than inadvertently compromising foundational principles like the presumption of innocence.

In criminal cases, the use of AI demands the utmost caution, particularly given the tangible risk of discrimination. Special care must be taken when sensitive data is involved, as mishandling such information can exacerbate biases and undermine fairness. Above all, the presumption of innocence must remain paramount, guiding every aspect of the judicial process and ensuring that the use of AI does not compromise this fundamental principle.

## 3. A Taxonomy of AI Judges: Assistant, Decision-Maker, Provocateur

The AI-equipped judge is no longer a futuristic abstraction; it is a rapidly approaching reality. The challenge ahead is not simply technical or legal but profoundly institutional and ethical: to ensure that AI systems support the human values at the heart of justice rather than undermining them. This requires transparency in design, equity in access, and a reaffirmation of the judge’s central role—not merely as a decision-maker but as an essential public reasoning agent in the service of democratic legitimacy and the rule of law.

[46] CEPEJ (n 10), 10.

When envisioning the role AI tools could play in courtrooms, it is crucial first to recognise the inherent tension and complexity within the judicial function itself. Judges are not monolithic; their roles range significantly depending on cultural and legal traditions of countries in which they operate. Judicial roles and functions thus vary enormously. The implications of deploying AI vary enormously depending on the context in which the technology is deployed, i.e., upon the specific use case and expectations surrounding that use case.

Here, by way of a preliminary typology of the diverse use cases, we distinguish the following three types of judicial functions and decision-makers (see *Table 1* below). First, there are judicial clerks who perform mostly administrative and assistive functions in a court. Second, judges could be seen as administrative bureaucrats handling simple cases such as default judgments, routine traffic violations or payment orders. The third category of a judge refers to the mythical “Judge Hercules” envisioned by Ronald Dworkin, who navigates complex webs of principle and policy to discern justice in “hard cases” of profound ambiguity.

## *3.1. The AI-Judicial Clerk*

Consider, at the outset, the gentlest application of AI within courts—the AI-equipped judicial clerk. In this case, AI tools could be used to assist with primarily administrative responsibilities, thereby providing essential but unobtrusive support to a human judge.

Such tasks might include managing documents, scheduling hearings, transcribing testimonies, and even preliminary legal research. Here, the opportunities for enhancement are immediately apparent. Judges burdened with overflowing caseloads can harness the speed and accuracy of AI, significantly reducing procedural delays and backlogs. The implications for access to justice are compelling. Quicker resolutions mean lower barriers, reduced costs, and, ideally, a more responsive judiciary. The promise of increased precision in managing case information further enhances judicial legitimacy as courts become demonstrably more organised, systematic, and effective.

Yet, even at this gentle level, the challenges become quickly apparent. AI tools, while proficient in data management, have limited competence in determining outcomes considered genuinely “just.” As humans, we tend to assimilate the concept of justice as deeply tied to human ethical sensibilities. Could a machine or an AI legal tool be trusted to render a decision that we, humans, could consider just? Might *any* sort of involvement in disposing of cases risk distorting outcomes?

This question echoes concerns discussed earlier in relation to Article 6 of the ECHR—particularly the right to a reasoned decision, the principle of equality of arms, and the need for genuine transparency in both the articulated outputs and underlying processes of legal reasoning. Even when AI systems provide articulated reasoning for their outputs, if these explanations, or the complex algorithmic bases from which they derive, cannot be meaningfully scrutinised or effectively challenged—due, for instance, to inherent model complexities, proprietary designs, or persistent doubts about the fidelity of the articulated reasoning to the actual inferential pathway—the adversarial process itself may be compromised.

## *3.2. An AI Bureaucratic Judge*

Moving further along the spectrum of integration of AI into the judicial function, we encounter what we might call the “bureaucratic judge.” Here, AI’s role expands from mere support to active decision-making, albeit in cases devoid of complex fact patterns or interpretive ambiguity.

One good example is cases concerning parking violations, contractual payment orders, or straightforward administrative sanctions decided primarily on written submissions, as is common in many jurisdictions. In such domains, the effects of AI integration would not be merely administrative but have some substantive implications. The deployment of AI tools could enhance judicial efficiency, eliminating time spent on repetitive tasks and enabling swift, standardised justice. Access and speed, again, are clear beneficiaries, reinforcing legitimacy and perceived fairness through consistency and predictability.

Nevertheless, even this ostensibly benign scenario warrants caution. Though “easy cases” related to parking violations and delayed payments might appear straightforward, AI-driven determinations can obscure the nuanced distinctions that human judges instinctively perceive.[47] What may initially seem like routine matters often involve subtle factual or legal ambiguities that require context-sensitive interpretation—an interpretive discretion that lies at the heart of human adjudication.

Replacing a human judge entirely in these circumstances risks over-standardisation, potentially diminishing a judge’s ability to recognise exceptions that justice necessarily demands in often difficult-to-define circumstances. As previously discussed in relation to Article 6 of the ECHR, particularly the right to a reasoned decision and the right to be heard, the absence of human discretion in even low-stakes matters could impair a party’s ability to challenge, understand, or appeal an outcome rendered by an AI system. Even where the facts appear uncontested, litigants may expect a process that allows for the recognition of their individual circumstances—a key dimension of procedural fairness.

In such cases, we believe that human oversight—or “human judge-in-the-loop”—is, therefore, essential to ensuring that the legal system continues to serve human interests. Indeed, compatibility with Article 6 and basic rule of law principles would require such human involvement. For example, the ECtHR has emphasised that even in streamlined or documentary proceedings, parties must retain the right to an oral hearing unless exceptional circumstances justify its omission. Fully automated adjudication of so-called “easy” cases risks bypassing this requirement altogether, thereby violating the principle of a public and oral hearing and eroding public confidence in the transparency and legitimacy of justice.

Moreover, transparent and auditable AI algorithms should be subject to continuous and rigorous scrutiny by standard-setting bodies and court administrative authorities. As previously highlighted, the adversarial principle and the right to equality of arms demand that all parties—not only the technologically sophisticated—must be able to understand, evaluate, and challenge the reasoning behind judicial outcomes. This is only possible if the systems used in decision-making are transparent and contestable. The use of closed, proprietary algorithms—particularly when administered by private actors—undermines this possibility and raises serious concerns about fairness, accountability, and due process.

[47] At the same time, there is no reason to believe that AI judges cannot be subtle and nuanced.

The question of full automation versus AI augmentation is thus not merely a technical or operational issue—it is a constitutional one, implicating fundamental rights and institutional integrity. Experimentation and processes of continual learning may provide the best pathway forward, but they must be grounded in legal safeguards and empirical evidence.

One obvious problem that such an argument raises concerns the question of the scope of such machinic authority—namely, which “easy” cases can safely be decided by AI, and at what point—or threshold—might human decision-making become mandatory? This threshold question is not one that can be resolved abstractly or left to developers or administrators alone. Ultimately, we need transparent criteria and practical case studies to determine precisely where the line is drawn, and we must ensure that AI complements rather than undermines judicial legitimacy, procedural fairness, and the public’s trust in the rule of law.

### *3.3. The AI “Judge Hercules”*

In the third instance, and at the extreme end of the judicial function, we encounter the appellate court judge, making complex decisions under conditions of factual and normative complexity. The implications of AI tools may differ significantly for the more sophisticated Judge Hercules, who possesses advanced legal reasoning and law-finding powers. For this class of cases are defined by their difficulty—questions not solvable through straightforward rule application but requiring complex legal interpretation, moral reasoning, and, indeed, wisdom.

Here, the promise of AI tools lies less in their function as assistants or decision-makers and more in their function as intellectual provocateurs. AI tools might serve as robust idea generators or inspiration, providing a human judge, Judge Hercules, with novel arguments, out-of-the-box insights based on existing jurisprudence, and predictive evaluations of potential consequences arising from particular factual circumstances.

An AI-powered synthetic provocateur (or “Socratic partner”) might stimulate deeper judicial reflection by challenging traditional interpretive frameworks and empowering the judge with a creative collaborator to render more compelling decisions.[48] In such instances, AI tools could never replace a human judge—for only Judge Hercules is capable of reaching fair, equitable, and just resolutions to complex cases. Despite the AI, Judge Hercules’ territory remains intrinsically human rooted not merely in logic or probability, but in empathy, morality, and societal values.

[48] Francisco Lara and Jan Deckers, ‘Artificial Intelligence as a Socratic Assistant for Moral Enhancement’ (2020) 13(3) *Neuroethics* 275–287.

More generally, the specter of AI usurping the judge’s role presents profound ethical risks. In practice, however, it depends on the relative merits of the human judge and AI judge. The worst-case scenario, a dystopian tableau of a human merely reciting the machine’s judgment, is one that the society must resolutely avoid.

The gravest danger of employing AI in these deeply interpretive contexts is the gradual erosion of human accountability, responsibility, moral deskilling, and the public’s trust in the judiciary.[49] Given these considerations, institutional safeguards in how such technologies are deployed in “hard” cases become indispensable.

Standard-setting authorities—independent, transparent, and accountable—must approve AI applications. Judges and policymakers alike must insist on clear ethical standards, transparent AI processes, and continuous judicial education about AI’s capacities and limitations.

Finally, the cultural context of judicial roles also matters immensely. Consider the contrast between a bureaucratic judge, merely a functionary dispensing routine decisions, and the quasi-divine adjudicator of complex rights disputes. AI tools deployed with a bureaucratic judge seem to align comfortably, enhancing decision-making efficiency without substantial ethical conflict.

Yet, in the realm of Judge Hercules, AI’s role seems to have only limited implications, preserving and accentuating human judgment rather than supplanting it. The integration of AI tools into courts requires careful judgment—an irony not lost upon observers. Policymakers must discern carefully which judicial functions are suitable for AI augmentation, which require cautious human-machine partnership, and which must remain sacrosanct human realms. By analysing these different aspects of AI integration, we intended to highlight that the process of transformation into an AI-equipped format of judicial decision-making is not a simplistic binary of human versus machine but rather a nuanced and dynamic interplay designed to reinforce the legitimacy, responsiveness, and fairness of the judiciary itself. It is this careful calibration, reflective and purposeful, that will define the AI-equipped justice of the future.

[49] Pak-Hang Wong, ‘Rituals and Machines: A Confucian Response to Technology-Driven Moral Deskilling’ (2019) 4(4) *Philosophies* 59.

## *3.4 Benchmarking Capabilities and Boundaries for Judicial AI*

Integrating AI into the judiciary requires moving beyond simplistic ‘human versus machine’ debates toward developing rigorous benchmarks to assess AI’s performance, reliability, and fairness across varied judicial functions. These benchmarks must clarify what LLMs can and cannot do in specific legal contexts while informing critical normative debates about appropriate uses of AI in justice delivery. Ensuring alignment with core ECHR principles, particularly Article 6, such frameworks are essential for guiding the responsible deployment of AI as a tool that enhances, rather than undermines, due process and the rule of law.

*Table 1. A Taxonomy of Judicial Functions & Possible Use Cases of AI*

| Taxonomy of Judicial Function | Type of Legal Work | Type of Procedure | Potential Benefits | Remaining Challenges |
| --- | --- | --- | --- | --- |
| **Judicial Clerk**<br>(AI as *Assistant*) | Administrative support, pre-trial preparation, research, document management, transcription. | Pre-trial, procedural, routine, non-dispositive tasks. | - Efficiency gains for human judges.<br>- Reduced backlogs and delays.<br>- Better organisation and resource allocation. | - Risk of unjust errors if AI outputs are relied upon uncritically.<br>- Black box opacity undermining transparency and accountability.<br>- Developer dominance without legal training raises procedural fairness concerns.<br>- *Article 6 Risks:* Reasoning, equality of arms, and |
| | | | | public trust. |
| **Bureaucratic Judge**<br><br>(AI as *Decision-Maker* in Routine Cases) | Simple, routine adjudication: e.g., parking violations, default judgments, payment orders. | Documentary proceedings where facts are uncontested and law is mechanical. | - Accelerated adjudication in high-volume, low-stakes cases.<br><br>- Standardisation and predictability.<br><br>- Expanded access to justice through procedural efficiency. | - Over-standardisation erodes discretion.<br><br>- Risk of excluding litigants’ individual circumstances and failing to see exceptional factors.<br><br>- Threshold ambiguity: when is a case “too complex” for AI?<br>- Absence of oral/public hearings.<br><br>*Article 6 Risks:* Right to a hearing, reasoned judgment, adversarial fairness. |
| **Judge Hercules**<br><br>(AI as *Provocateur* in “Hard” Cases) | High-level legal interpretation, gap-filling, policy reasoning, precedent shaping. | Dealing with cases litigated in appellate courts. | Appellate or constitutional cases involving normative and factual complexity. | - Stimulates deeper judicial reflection.<br><br>- AI can propose novel arguments or detect jurisprudential patterns.<br><br>- Supports—but does not replace—human interpretation. |

# 5. Conclusion

The integration of AI in judicial systems offers benefits like improved efficiency, bias detection, and error reduction, but also raises concerns about upholding justice principles. Fully autonomous robot judges remain both technically premature and ethically fraught, as current AI lacks the ability to provide legally sufficient reasoning, ensure human accountability, or exercise moral discretion. These limitations risk undermining core Article 6 ECHR guarantees, including the right to a fair trial and judicial independence, posing significant challenges for AI-equipped adjudication.

Nevertheless, the ECtHR’s conception of the Convention as a “living instrument” suggests that the possibility of AI judges cannot be entirely ruled out in the long term. Any future deployment of such systems must, however, satisfy stringent legal and ethical requirements—ensuring transparency, accountability, and fairness—while preserving the irreplaceable human qualities of empathy, moral reasoning, and contextual understanding that underpin legitimate judicial decision-making.

The real challenge, then, lies not in AI itself but in the limitations it brings and the frameworks and settings within which it is deployed. Technology must adapt to serve the rule of law, not the reverse. As underscored by emerging regulatory efforts, particularly those mandating high standards for AI used in legal analysis or decision-making, it is imperative that legal professionals remain central to the development and oversight of these tools. Only through such careful stewardship can we ensure that AI enhances, rather than undermines, the principles of fairness, justice, and human dignity upon which any credible legal system ultimately depends.

# Author Profiles

**Dr. Vytautas Mizaras** is a Judge of the Constitutional Court of Lithuania and professor of law at Vilnius University Faculty of Law Prof. V. Mizaras is widely recognised as the country’s leading authority on intellectual property, media law and human rights. His scholarship includes the landmark monograph Copyright Law (2008, 2009) and numerous peer-reviewed articles that have shaped Lithuanian civil law in general and intellectual-property in particular doctrine. Before joining the bench, In May 2021, Prof. Mizaras became a Judge of the Constitutional Court of the Republic of Lithuania.

**Dr. Paulius Jurčys** is a technology lawyer and an attorney-at-law licensed in California with 15+ years of experience in the areas of IP, copyright, and data privacy. He is a Co-Founder and Chief Privacy & AI Officer at Prifina, a personal data technology company based in San Francisco. Paul is an affiliate fellow at CopyrightX, a course offered by Harvard Berkman Klein Center for Internet & Society and a senior lecturer at Vilnius University Law Faculty) where he teaches courses on data privacy and copyright law. Paul Jurcys holds a Ph.D. Degree (Kyushu University) and LL.M. Degree (Harvard Law School).

**Dr. Mark Fenwick** is Professor of International Business Law at Kyushu University. His primary research interests are in the fields of business regulation in a networked age, and law and social theory. He is an author or editor of over 20 books and over 50 law review articles. He has also done research for the EU, the OECD, and the World Bank. He has a master’s and Ph.D. from the Faculty of Law, University of Cambridge (Queens’ College), and has been a visiting professor at Duke University, the University of Hong Kong, and the National University of Singapore.

**Dr. Brian D. Earp** is Associate Professor of Biomedical Ethics at the Yong Loo Lin School of Medicine, National University of Singapore, where he directs the Oxford-NUS Centre for Neuroethics and Society. He serves as Associate Director of the Yale-Hastings Program in Ethics and Health Policy and is a Research Fellow at the University of Oxford’s Uehiro Centre for Practical Ethics. Trained in philosophy, psychology, and cognitive science, Earp investigates moral psychology, bodily autonomy, and the ethics of emerging technologies, including AI. He is co-author, with Julian Savulescu, of *Love Drugs: The Chemical Future of Relationships* (Stanford University Press, 2020).

**Dr. Souichirou Kozuka** is Professor of Law at Gakushuin University in Tokyo and a leading authority on Japanese commercial and corporate law. He earned his Ph.D. in Law from the University of Tokyo and pursues a comparative perspective on corporate governance, contract reform, and emerging technology regulation. His scholarly range extends to maritime, air, and space law; he co-chaired the International Bar Association’s Space Law Committee (2016–17) and serves as a correspondent for UNIDROIT. Prof. Kozuka is an academic member of the European Corporate Governance Institute and a regular contributor to OECD forums.

**Dr. Sebastian Porsdam Mann** is Assistant Professor at the Center for Advanced Studies in Bioscience Innovation Law (CeBIL), University of Copenhagen, and a Visiting Research Fellow at the University of Oxford, where he investigates the human right to science, neuroethics, and governance of emerging technologies such as generative AI and blockchain. Trained in philosophy, psychology, and neuroscience at the University of Cambridge (BA, Ph.D.) he is completing a DPhil in international human-rights law at Oxford. Before joining CeBIL, he held postdoctoral appointments at Harvard Medical School’s Center for Bioethics and at Oxford’s Uehiro Centre for Practical Ethics.

**Dr. Yogesh K. Dwivedi** is a Distinguished Professor in the Department of Information Systems & Operations Management and a Senior Research Scholar at the Interdisciplinary Research Center for Finance and Digital Economy (IRC-FDE) at King Fahd University of Petroleum and Minerals in Dhahran, Saudi Arabia. He also holds an Honorary Professorship at the School of Management, Swansea University, UK. His research interests lie at the intersection of Information Systems, Marketing, and Operations Management, focusing on emerging digital technologies and innovations, including generative AI, digital government, and digital and social media marketing, within organisations in the context of emerging markets.